# Soft Skills in the AI-Driven Software development and design

Peter Kokol[1,3*], Bojan Žlahtič[1], Marko Kokol[2]

[1] Faculty of Electrical Engineering and Computer Science (FERI), University of Maribor, Koroška cesta 46, 2000 Maribor, Slovenia

[2] Borzen, d.o.o., Dunajska cesta 156, 1000 Ljubljana, Slovenia

[3] Community Health Center dr. Adolf Drolc, 2000, Maribor, Slovenia

***Corresponding Author:**

Prof. Dr. Peter Kokol, peter.kokol@um.si

### Abstract

**Context:** As generative artificial intelligence (GenAI) and autonomous coding agents make syntax production abundant, software organizations must reconsider what separates effective engineers from interchangeable tool operators.

**Objectives:** We advance an evidence-backed position that soft skills are substantially more critical in the AI age than before, and analyze which of ten core competencies are appreciating fastest and why.

**Methods:** Following Synthetic Knowledge Synthesis (SKS) methodology, we examined 1,425 Scopus records (1983–2027; relative recall RI = 0.95 against 100 seed papers), combining VOSviewer mapping with trajectory profiling across ten soft skills (2015–2022 vs. 2023–2026 annual rates and GenAI vs. classical AI prevalence).

**Results:** Although 64.0% of records appeared in 2023–2027, attention is sharply uneven. Four verification and co-creation capabilities lead GenAI acceleration: critical thinking (14.6x annual velocity; 3.22x GenAI enrichment), problem-solving (9.6x; 1.64x), teamwork and collaboration (6.5x; 1.31x), and creativity (4.4x; 1.46x). Emotional intelligence, leadership, communication, and time management remain scarce in GenAI studies despite intensifying workplace need, while adaptability (12.0x) and conflict resolution (1.9x) exhibit heavy technical polysemy.

**Conclusion:** Far from peripheral, soft skills now form the binding human bottleneck of AI-augmented software engineering and require urgent rebalancing across practice, education, and research.

## 1. Position and Motivation: Code Abundance and Human Scarcity

Every wave of software automation invites the same flawed assumption: that more capable tools diminish the human side of engineering. In the era of generative artificial intelligence (GenAI), large language models (LLMs), and agentic coding assistants, the reverse holds true. We contend that soft skills are not merely still valuable—they are decisively more important for software engineers today than in any previous technological era.

This claim rests on economic complementarity. When neural assistants draft boilerplate, synthesize tests, and write documentation at near-zero marginal cost [4,5], syntactic fluency ceases to be a scarce differentiator. Value concentrates instead in complementary human work that probabilistic models cannot reliably own: framing ambiguous stakeholder needs, auditing plausible yet subtly flawed outputs, exercising original architectural judgment, negotiating trade-offs, and sustaining psychological safety inside hybrid human–AI teams [5,6,9,10]. Whereas pre-AI developers spent most of their cognitive budget translating specifications into valid syntax, AI-era engineers spend a rising share deciding what deserves to be built, verifying trustworthiness, and aligning people and autonomous agents around shared goals [8,11].

Yet mainstream software engineering (SE) scholarship remains disproportionately focused on coding benchmarks rather than the human competencies required to govern AI safely [4,6]. To ground our opinion empirically, we examine two questions: (1) How has the GenAI transition reshaped research trajectories across ten canonical soft skills? (2) Which specific competencies are appreciating most sharply in AI-augmented SE, and through what mechanisms?

## 2. Empirical Grounding via Synthetic Knowledge Synthesis

To synthesize a rapidly expanding, multi-decade corpus without the scalability limits of manual systematic reviews, we applied Synthetic Knowledge Synthesis (SKS), formalized by Kokol [1] as a reproducible, semi-automated triangulation of bibliometrics, VOSviewer mapping, and inductive content analysis, and demonstrated in AI-enabled SE by Kokol [2].

On December 4, 2026, we executed an unrestricted Scopus TITLE-ABS-KEY query intersecting (i) non-technical skill descriptors plus ten core soft skills (communication, critical thinking, problem-solving, teamwork and collaboration, adaptability, emotional intelligence, time management, leadership, creativity, and conflict resolution), (ii) SE roles and teams, and (iii) classical AI/ML alongside GenAI, LLM, and agentic terms. Validated via Lagisz et al.'s relative recall protocol [3] against 100 Scopus-indexed seed studies, iterative refinement achieved RI = 0.95 (95/100 retrieved, exceeding 0.90), yielding 1,425 records (1983–2027, including 17 early-access 2027 items). Author keywords from 1,137 records were harmonized via a custom thesaurus (3,889 to 3,591 terms) and clustered in VOSviewer (75 core terms, occurrence >= 8; five clusters).

To construct Figure 1 and Table 1 reproducibly, we concatenated and lowercased each record's title, abstract, and author keywords, applying word-boundary regular expressions to partition the corpus into GenAI/LLM ($n = 427$; 30.0%) versus classical AI/ML ($n = 998$; 70.0%) subsets and to tag each of the ten skills. For every skill $k$, we computed: (a) annual velocity multiplier $V_k = (n_{\text{k,2023–2026}}/4)/(n_{\text{k,2015–2022}}/8)$, excluding the 17 partial early-access 2027 items from the rate denominator; (b) GenAI prevalence ratio $R_{\text{GenAI,k}} = (n_{\text{k,GenAI}}/427)/(n_{\text{k,Classical}}/998)$; and (c) post-2023 share $S_{\text{23+,k}} = n_{\text{k,2023–2027}}/n_{\text{k,total}}$ (Figure 1b bubble area scaled by $\sqrt{n_{\text{k,total}}}$). Triangulating $R_{\text{GenAI,k}}$ with VOSviewer clusters separated Tier 1 (GenAI-enriched human core, $R_{\text{GenAI,k}} > 1.0$), Tier 2 (human skills below the 8-occurrence core with $R_{\text{GenAI,k}} < 1.0$), and Tier 3 (polysemic terms clustering inside technical ML Cluster 2). Finally, under IST's word ceiling, 15 references were purposively budgeted across three strata: methodological foundations [1–3], top-cited corpus and IST anchors [4–6,15], and 2024–2026 flagship SE studies [7–14] backing each mechanism in Table 1.

## 3. Which of the Ten Soft Skills Are Rising Fastest—and Why?

Corpus dynamics confirm an unmistakable inflection: 64.0% of all records (n = 912) appeared in 2023–2027, leaping from 67 papers (2023) to 161 (2024), 353 (2025), and 314 (2026), with 84.0% of national contributions concentrated in Asia, Europe, and North America. Crucially, however, this wave has not elevated all ten soft skills equally. Figure 1 and Table 1 classify them into three strategic tiers reflecting empirical velocity, GenAI enrichment, and underlying workplace mechanisms.

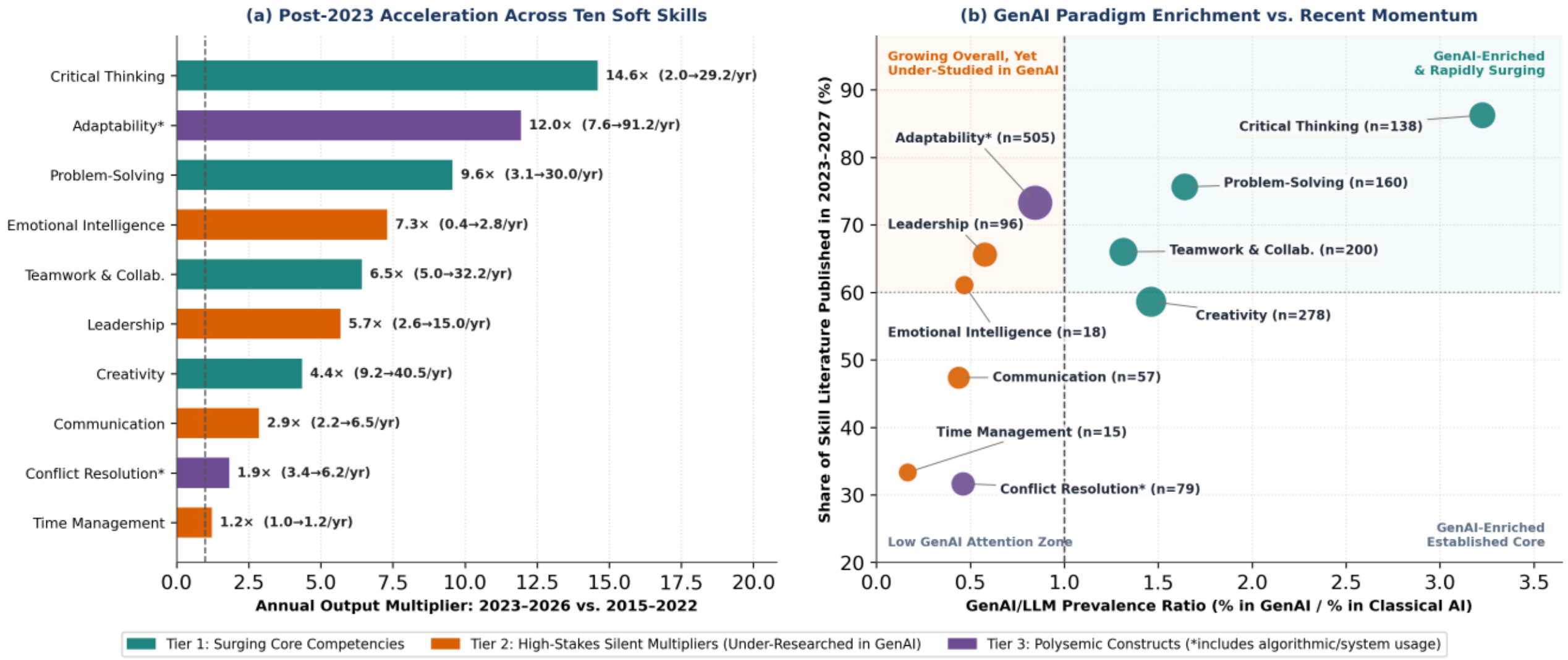

**Figure 1.** Trajectories of ten soft skills across 1,425 Scopus studies: (a) post-2023 annual velocity multiplier (2023–2026 vs. 2015–2022); (b) GenAI/LLM prevalence ratio vs. 2023–2027 share (*dual technical/human polysemy).

## 3.1. Tier 1: Surging Verification and Co-Creation Imperatives

Four competencies sit at the center of AI-era transformation, combining steep post-2023 growth with strong enrichment in GenAI/LLM scholarship (Figure 1, teal quadrant).

Critical thinking shows the sharpest surge, accelerating 14.6x (2.0 to 29.2 papers/year; 86.2% post-2023) and appearing 3.22x more often in GenAI/LLM studies than classical AI work. LLMs invert verification: generated code appears syntactically polished while hiding hallucinated APIs, security bugs, or broken edge cases. Disciplined skepticism is therefore vital to audit outputs and counter the cognitive atrophy paradox, wherein passive delegation erodes debugging and analytical fluency [7,12].

Problem-solving accelerated 9.6x (3.1 to 30.0 papers/year; 8.0x for explicit 'problem-solving skill*' mentions; 1.64x GenAI enrichment). Because models excel at well-bounded local subproblems, human engineers are pushed upstream to ambiguous problem framing, architectural decomposition, constraint prioritization, and cross-system failure diagnosis beyond model context limits [4,6].

Teamwork and collaboration rose 6.5x (5.0 to 32.2 papers/year; 1.31x GenAI enrichment), propelled by human–AI collaboration (100% of keyword occurrences in 2024–2026). Teams now orchestrate hybrid human–AI and multi-agent pipelines, requiring redefined agile roles, collective accountability for AI-authored pull requests, and calibrated cognitive and affective trust [5,9,14].

Creativity grew 4.4x (to 40.5 papers/year) and appears in 25.1% of GenAI/LLM papers (1.46x enrichment). As boilerplate commoditizes, competitive advantage shifts to divergent ideation and non-obvious design—while human originality must actively resist LLM-driven homogenization toward generic modal solutions [8,13].

**Table 1.** Strategic re-ranking of ten soft skills in AI-era software engineering, linking corpus metrics to mechanisms of AI-driven value amplification.

| Tier & Soft Skill | n (Post-23%) | Velocity \| GenAI Ratio | Why Importance Increases in the AI Age |
| --- | --- | --- | --- |
| **T1: Critical Thinking** | 138 (86.2%) | 14.6x \| 3.22x | Auditing probabilistic LLM code for hallucinations/security flaws; preventing cognitive atrophy [7,12]. |
| **T1: Problem-Solving** | 160 (75.6%) | 9.6x \| 1.64x | Upstream problem framing, system decomposition, and diagnosing failures outside model context [4,6]. |

| Tier & Soft Skill | n (Post-23%) | Velocity \| GenAI Ratio | Why Importance Increases in the AI Age |
| --- | --- | --- | --- |
| **T1: Teamwork & Collab.** | 200 (66.0%) | 6.5x \| 1.31x | Orchestrating hybrid human–AI/multi-agent pipelines, shared PR accountability, dual trust [5,9,14]. |
| **T1: Creativity** | 278 (58.6%) | 4.4x \| 1.46x | Differentiating via original architecture and resisting LLM-driven statistical homogenization [8,13]. |
| **T2: Emotional Intell.** | 18 (61.1%) | 7.3x \| 0.47x | AI lacks empathy; humans absorb psychological safety, automation anxiety, and client sensing [10]. |
| **T2: Leadership** | 96 (65.6%) | 5.7x \| 0.58x | Redesigning junior mentoring, ethical/security guardrails, and AI adoption culture [5,6]. |
| **T2: Communication** | 57 (47.4%) | 2.9x \| 0.44x | Natural language becomes an executable spec interface; stakeholder negotiation stays human [5]. |
| **T2: Time Management** | 15 (33.3%) | 1.2x \| 0.17x | Managing the hidden 'verification tax' of verbose AI PRs and parallel agent context switching. |
| **T3: Adaptability*** | 505 (73.3%) | 12.0x \| 0.84x | Polysemic with adaptive systems; human agility vital under quarterly AI toolchain turnover [6]. |
| **T3: Conflict Resolution*** | 79 (31.6%) | 1.9x \| 0.46x | Polysemic with merge conflicts; new disputes over AI ownership/risk; LLM conflict sims [11]. |

## 3.2. Tier 2: High-Stakes Silent Multipliers Under-Researched in GenAI

Equally revealing are four competencies whose practical workplace importance is intensifying even as GenAI scholarship neglects them (Figure 1, orange points; all below the 8-occurrence VOSviewer core).

Emotional intelligence rose 7.3x from a tiny baseline (0.4 to 2.8 papers/year), totaling only 18 papers (3 in GenAI/LLM). Because AI lacks genuine empathy and moral accountability, the full burden of psychological safety, managing automation anxiety, and reading unspoken client frustration intensifies on human teammates [10].

Leadership grew 5.7x (n = 96; 0.58x GenAI ratio). Automating entry-level coding disrupts traditional junior apprenticeship ladders; technical leaders must deliberately redesign mentoring, enforce AI-artifact governance, and steer team culture [5,6].

Communication rose modestly (2.9x; n = 57; 0.44x ratio), understating a dual shift: natural language is now an executable interface (specification and context engineering), while persuasive human dialogue remains indispensable for aligning cross-functional stakeholders [5].

Time management showed minimal scholarly growth (1.2x; n = 15; 1 GenAI paper), yet its nature is shifting rapidly. Faster draft coding introduces a hidden verification tax—reviewing verbose AI pull requests, tracing subtle agent flaws, and managing parallel context switches—elevating attention governance over typing speed.

## 3.3. Tier 3: Polysemic Competencies Requiring Human Reframing

Two competencies exhibit strong terminological polysemy (Figure 1, purple points). Adaptability posted 12.0x growth (n = 505), yet clustered inside technical machine-learning literature (0.84x GenAI ratio) because SE papers predominantly denote adaptive software architectures rather than human agility. Still, human adaptability is patently more vital as models and agent frameworks turn over quarterly rather than over multi-year cycles [6]. Conflict resolution grew slowly (1.9x; n = 79; 31.6% post-2023) and historically meant automated merge-conflict handling; today, socio-technical conflicts over AI-code ownership, risk tolerance, and attribution are proliferating—even motivating LLM-based conflict-training simulators [11].

## 4. Rebalancing Practice, Education, and Research

Accepting that soft skills now govern the return on AI investment implies three immediate shifts. First, engineering managers must redesign hiring and evaluation around code auditing, problem framing, collaborative review, and ethical stewardship—augmented where suitable by objective, artifact-grounded analytics [15]—rather than syntax recall. Second, universities should replace tool bans or unguided use with verification-first curricula pairing oral code defenses, structured reflection, and simulated team conflict exercises [7,11]. Third, SE researchers must close the citation asymmetry exposed by SKS: technical GenAI artifacts garner rapid citations, whereas longitudinal industrial studies of emotional intelligence, leadership, communication, and Global South teams remain scarce.

Four threats to validity apply: (i) technical polysemy in TITLE-ABS-KEY retrieval (disambiguated qualitatively via SKS (ii) single-database Scopus scope (RI = 0.95 [3], excluding preprints); (iii) early-stage citation and velocity volatility given that 48.0% of records stem from 2025–2027*; and (iv) binary metadata tagging rather than full-text scoring.

## 5. Conclusion

Applying SKS across 1,425 studies demonstrates that generative AI has inverted software engineering's skill hierarchy: as code becomes abundant, soft skills become the binding constraint on reliability, originality, and team cohesion. Critical thinking, problem-solving, hybrid teamwork, and creativity are already surging to the forefront, while emotional intelligence, leadership, communication, time governance, human adaptability, and socio-technical conflict resolution act as urgent, under-studied multipliers. In the AI age, soft skills are no longer 'soft'—they are core engineering.